\documentclass[preprint,12pt]{elsarticle}

\usepackage[
  colorlinks=true,
  linkcolor=blue,
  citecolor=blue,
  urlcolor=blue
]{hyperref}

\usepackage{amssymb}
\usepackage{amsmath}
\usepackage{amsthm}

\usepackage{lineno}

\theoremstyle{plain}
\newtheorem{thm}{Theorem}
\newtheorem{lem}{Lemma}

\newtheorem{prop}{Proposition}
\newtheorem{cor}{Corollary}

\theoremstyle{definition}
\newtheorem{de}{Definition}

\theoremstyle{remark}

\newtheorem*{assum}{Assumption}

\newcommand{\bm}[1]{{\mbox{\boldmath $#1$}}}

\journal{Theoretical Computer Science}

\begin{document}

\begin{frontmatter}



\title{A Strict Infinite Hierarchy of Chemical Reaction Regular Languages: Resolving a Conjecture on Shuffle-Dyck Languages} 


\author{Fumiya Okubo} 

\affiliation{organization={Faculty of Information Science and Electrical Engineering, Kyushu University},
            addressline={744 Motooka, Nishi-ku}, 
            city={Fukuoka},
            postcode={819-0395}, 
            country={Japan}}

\begin{abstract}
In this paper, we investigate the hierarchy of language classes generated by chemical reaction regular grammars (CRRGs) with bounded background set size.
For each $k \ge 1$, we show that the partially balanced language $B_{k+1}$ cannot be generated by any CRRG with at most $k$ background symbols.
Hence, the classes $k$-$\mathcal{CRRL}^{\lambda}$ form a strict infinite hierarchy.
Based on the known representation theorem, this result resolves a conjecture by Jantzen concerning the full trios generated by the languages $B_k$, also known as Shuffle-Dyck languages.
The proof employs an effective language-preserving construction and considers the computational complexity of the nonemptiness problem.
If this hierarchy were to collapse, any CRRG could be transformed into an equivalent CRRG with a fixed background set size within primitive recursive time.
Together with primitive recursive decidability of nonemptiness for fixed background set size, this would lead a primitive recursive time algorithm for general nonemptiness, contradicting its Ackermann-hardness.
Furthermore, we show that this hierarchy remains strict even when restricted to any fixed alphabet containing at least two symbols. We also show that $\mathcal{CRRL}^{\lambda}$ is not a principal full semi-AFL.
Additionally, we derive optimal upper bounds on the minimum background set size required under the operations of union, intersection, and shuffle, and we obtain the corresponding hierarchy for counter machines and Petri nets with states.
\end{abstract}




\end{frontmatter}



\section{Introduction}
As formal models for exploring interactions between biochemical reactions, Ehrenfeucht and Rozenberg introduced and investigated reaction systems in \cite{ehrenfeucht2007reaction}.
Inspired by the notion of reaction systems, reaction automata (RAs) were introduced in \cite{okubo2012reaction} as computing machine models to accept string languages with multiset storage that represents the number of individual objects present in a test tube.
In subsequent studies, the computational capabilities of RAs and their subclasses have been investigated in \cite{okubo2012properties}, and a restricted model called chemical reaction automata (CRAs) was introduced in \cite{okubo2016computational}, where no inhibitor is involved in each reaction.
CRAs in a maximally parallel manner were shown to have Turing universal computing capability, while the class of languages accepted by CRAs with $\lambda$-input mode in a sequential manner coincides with the class of Petri net languages of $L^\lambda$-type, defined in \cite{peterson1977petri}, \cite{Peterson1981}, in which a set of final marking is defined and erasing labeling is allowed.

To investigate language generation that incorporates chemical reactions as an auxiliary mechanism, chemical reaction regular grammars (CRRGs) were introduced in \cite{okubo2022chemical} as a formal grammatical formulation with multiset storages.
Briefly, a CRRG is a regular grammar with multiset storage, where nonterminal symbols control the derivation and objects in a finite background set are consumed and produced by rewriting rules.
The class of languages generated by CRRGs was shown to coincide with the class of languages accepted by CRAs with $\lambda$-input mode in a sequential manner.
Thus, this language class is also characterized by Petri nets of $L^\lambda$-type and partially blind one-way multicounter machines defined in \cite{greibach1978remarks}.
Furthermore, the subclass $k$-$\mathcal{CRRL}^{\lambda}$ was considered by restricting the size of background set to at most $k$, and it was shown that $k$-$\mathcal{CRRL}^{\lambda} = \widehat{\mathcal M}(B_k)$, where $B_k$ is the variant of the Dyck language, called a partially balanced language, of $k$ distinct parentheses and $\widehat{\mathcal M}(B_k)$ denotes the least full trio containing $B_k$.
The partially balanced language $B_k$ coincides with the language $C_k$ defined in \cite{jantzen1979hierarchy} as the shuffle of $k$ copies of the $1$-Dyck language over mutually disjoint alphabets.
Recently, the partially balanced languages are also called Shuffle-Dyck languages, and have been used as benchmarks to investigate counting abilities of deep neural network models, such as LSTMs and Transformers, together with the Dyck languages (\cite{suzgun2019lstm}, \cite{bhattamishra2020ability}).
These have also been used for pre-pretraining of large language models (LLMs) (\cite{hu2025between}).

Whether increasing the size of the background set strictly increases the generative capacity of CRRGs is an important question, as it helps clarify which resources characterize their generative capacity.
This problem is equivalent to a conjecture posed by Jantzen in \cite{jantzen1979hierarchy} in the study of Petri net languages.
Jantzen showed that $\mathcal M(C_k)\subsetneq\mathcal M(C_{k+1})$ for every $k\ge1$, where $\mathcal M(C_k)$ denotes the least trio containing $C_k$.
Further, he conjectured that a similar hierarchy holds for the corresponding full trios, which also allow erasing homomorphisms.

In this paper, we resolve Jantzen’s conjecture affirmatively by showing that $B_{k+1}\notin k$-$\mathcal{CRRL}^{\lambda}$ for every $k\ge1$. 
Hence, we obtain the strict infinite hierarchy
\[
k\text{-}\mathcal{CRRL}^{\lambda} \subsetneq (k+1)\text{-}\mathcal{CRRL}^{\lambda}.
\]
Our proof uses the representation theorem above and the difference in the complexity of nonemptiness problems with and without a fixed bound on the size of background set.
Assuming that $B_{k+1} \in k$-$\mathcal{CRRL}^{\lambda}$, we show that any CRRG can be transformed into a $k$-CRRG generating the same language in primitive recursive time (Lemma \ref{lem-down}).
Since nonemptiness for $k$-CRRGs is decidable in primitive recursive time (Theorem \ref{thm-ne_kcrrg}), this would give a primitive recursive time algorithm for nonemptiness for arbitrary CRRGs (Theorem \ref{thm-hierarchy}) under the assumption. This contradicts Ackermann-hardness of nonemptiness for arbitrary CRRGs (Theorem \ref{thm-ne_crrg}).

We also show that the strict hierarchy holds for CRRGs with any fixed alphabet of at least two symbols, and that $\mathcal{CRRL}^{\lambda}$ is not a principal full semi-AFL.
Further, we consider the minimum size of background set as a measure of the descriptional complexity of CRRLs and show that the upper bounds under union, intersection, and shuffle are optimal by applying the strict hierarchy.
Finally, the corresponding hierarchies for partially blind counter machines, labelled VASSes, and Petri nets with states are also obtained.

The remainder of this paper is organized as follows.
Section \ref{sec-pre} provides the basic notions, definitions and known results.
In Section \ref{sec-main}, we give effective constructions and complexity results for nonemptiness, and prove the main theorem regarding the strict hierarchy for CRRGs.
Section \ref{sec-conseq} presents consequences of the hierarchy, and Section \ref{sec-related} discusses related work.
Finally, concluding remarks and future research topics are briefly discussed in Section \ref{sec-concl}.

\section{Preliminaries} \label{sec-pre}
\subsection{Basic notations}
We assume that the reader is familiar with the basic notions of formal language theory. For unexplained details, refer to \cite{HMU:03}.
The set of nonnegative integers and the set of integers are denoted by $\mathbb{N}$ and $\mathbb{Z}$, respectively.
Let $V$ be a finite alphabet. 
For a set $U \subseteq V$, the cardinality of $U$ is denoted by $|U|$. 
The length of a string $x$ is denoted by $|x|$.  
The number of occurrences of $a$ in a string $x$ is denoted by $|x|_a$.
The set of all finite-length strings over $V$ is denoted by $V^*$.
The empty string is denoted by $\lambda$.

Let $V$ and $U$ be two alphabets. 
A homomorphism $h: V^* \to U^*$ is defined by $h(a) \in U^*$ for each $a \in V$, where $h(\lambda)=\lambda$ and $h(ax)=h(a)h(x)$ for each $a \in V$, $x \in V^*$.
A homomorphism $h$ is extended to a language as $h(L) =\{ h(w) \mid w \in L \}$.
The inverse homomorphism of $h$, denoted by $h^{-1}$, is defined by $h^{-1}(w) = \{ x \in V^* \mid h(x) = w \}$ for $w \in U^*$.
For $L\subseteq U^*$, we define $h^{-1}(L)=\{x\in V^*\mid h(x)\in L\}$.
For $U\subseteq V$, the projection $\pi_U:V^*\to U^*$ is the homomorphism defined by $\pi_U(a)=a$ for $a\in U$ and $\pi_U(a)=\lambda$ for $a\in V - U$.

For $u,v\in V^*$, the shuffle of $u$ and $v$ is defined by
\begin{align*}
\mathrm{shuf}(u,v) = \{u_1v_1\cdots u_m v_m \mid \, &m\ge 1,\ u=u_1\cdots u_m,\ v=v_1\cdots v_m,\\
&u_i,v_i\in V^* \text{ for } 1 \le i \le m \}.
\end{align*}
For languages $L_1,L_2\subseteq V^*$, we define $\mathrm{shuf}(L_1,L_2)=\bigcup_{u\in L_1,\,v\in L_2}\mathrm{shuf}(u,v)$.

A finite state transducer is a $6$-tuple $T=(Q,\Sigma,\Delta,\delta,q_0,F)$, where $Q$ is a finite set of states, $\Sigma$ and $\Delta$ are the finite input and output alphabets, respectively, $\delta:Q\times(\Sigma\cup\{\lambda\}) \to 2^{Q\times(\Delta\cup\{\lambda\})}$ is a transition function, $q_0\in Q$ is the initial state, and $F\subseteq Q$ is the set of final states.
We extend $\delta$ to $\delta:Q\times\Sigma^*\to 2^{Q\times\Delta^*}$ using the same notation.
The extension is the least family of sets satisfying the following conditions:
\begin{itemize}
    \item $(p,\lambda)\in\delta(p,\lambda)$ for each $p\in Q$;
    \item if $(q,y)\in\delta(p,x)$ and
    $(r,b)\in\delta(q,a)$ is an original transition,
    then $(r,yb)\in\delta(p,xa)$.
\end{itemize}
For $x\in\Sigma^*$ and $L\subseteq\Sigma^*$, we define $T(x)=\{y\in\Delta^*\mid (q,y)\in\delta(q_0,x), \, q \in F \}$ and $T(L)=\bigcup_{x\in L}T(x)$.

\subsection{Abstract families of languages}
We follow \cite{berstel1979transductions} for the terminology regarding abstract families of languages.
A family of languages is called a trio (full trio)  if it is closed under nonerasing (resp. arbitrary) homomorphisms, inverse homomorphisms, and intersection with regular languages. 
A trio (full trio) is called a semi-AFL (resp. full semi-AFL) if it is closed under union.
A full semi-AFL is called principal if it is the least full semi-AFL containing some single language.
For a language $L$, we denote by $\mathcal{M}(L)$ and $\widehat{\mathcal{M}}(L)$ the least trio and the least full trio containing $L$, respectively.

\subsection{Multisets and operations}
We use the basic notations and definitions for multisets that follow \cite{calude2001multiset}.
A multiset $\mu$ over an alphabet $V$ is a mapping $\mu: V \to \mathbb{N}$.
By $V^{\#}$ we denote the set of all multisets over $V$ which includes the empty multiset 
$\mu_{\lambda}$. 
A multiset $\mu$ over $V(=\{a_1,a_2,\cdots,a_n\})$ may be represented by any permutation of the string $x = a^{\mu(a_1)}_1 \cdots a^{\mu(a_n)}_n$,  where $a_i^0=\lambda$ for $1\leq i\leq n$.  

For multisets $\mu_1$ and  $\mu_2$ over $V$, one relation and two operations 
are defined as follows:
\begin{itemize}
\item Inclusion : $\mu_1 \subseteq \mu_2$ if $\mu_1(a) \le \mu_2(a)$, for each $a \in V$,
\item Sum : $(\mu_1 + \mu_2)(a) = \mu_1(a) + \mu_2(a)$, for each $a \in V$,
\item Difference : $(\mu_1 - \mu_2)(a) = \mu_1(a) - \mu_2(a)$, for each $a \in V$  (for the case 
$\mu_2 \subseteq \mu_1$).
\end{itemize}

\subsection{Dyck languages and partially balanced languages}
For a positive integer $n$, let $\Sigma_n = \{ a_i \mid 1 \le i \le n \}$ and $\bar{\Sigma}_n = \{ \bar{a}_i \mid 1 \le i \le n \}$ be the sets of left and right parentheses of $n$ distinct symbols.
A string $w \in (\Sigma_n \cup \bar{\Sigma}_n)^*$ is called partially balanced parentheses if for each $1 \le i \le n$,
\begin{itemize}
    \item[(1)] $|w|_{a_i} = |w|_{\bar{a}_i}$, and 
    \item[(2)] $|w'|_{a_i} \ge |w'|_{\bar{a}_i}$ for any prefix $w'$ of $w$.
\end{itemize}
The set of all partially balanced parentheses over $\Sigma_n \cup \bar{\Sigma}_n$ is called a partially balanced language of $n$ distinct parentheses, which is denoted by $B_n$.

The Dyck language $D_n$ consists of the strings in $B_n$ where parentheses are properly nested, that is, when a string $w$ is scanned from left to right, each right parenthesis $\bar{a}_i$ must match the most recent unmatched left parenthesis, which must be $a_i$.
For example, $a_1 a_2 \bar{a}_1 \bar{a}_2$ belongs to $B_2$ but not to $D_2$.  

The partially balanced language $B_n$ coincides with the language $C_n$ introduced by Jantzen \cite{jantzen1979hierarchy} to investigate the language classes generated by Petri nets.
Indeed, $C_n$ is defined as the shuffle of $n$ copies of the $1$-Dyck language over mutually disjoint alphabets.
Thus, a string belongs to $C_n$ if and only if its projection onto each pair of parentheses is a string in $1$-Dyck.
This is equivalent to conditions (1) and (2) above.

\subsection{Chemical reaction regular grammars}

\begin{de}[Chemical reaction regular grammars]
A chemical reaction regular grammar (CRRG) is defined by $G = (U, V, \Sigma, P, S)$, 
where $U, V, \Sigma$ are mutually disjoint and, 
\begin{itemize}
    \item $U$ is a finite set (called background set) of objects,
    \item $V$ is a finite set of nonterminal symbols,
    \item $\Sigma$ is a finite set of terminal symbols, 
    \item $P \subseteq (V \cdot U^\#) \times (\Sigma \cup \{ \lambda \}) \cdot (V \cup \{ \lambda \}) \cdot U^\#$ is a finite set of rewriting rules,
    \item $S \in V$ is an initial symbol.
\end{itemize}
\end{de}
Each rule in $P$ is also written as $u \to v$ with $u \in V \cdot U^\#$ and $v \in (\Sigma \cup \{ \lambda \}) \cdot (V \cup \{ \lambda \}) \cdot U^\#$.
For two sentential forms $u = x X \alpha$ and $v = y Y \beta$, a binary relation $\Rightarrow_G$ is defined by $u \Rightarrow_G v$ if and only if $X \mu_1 \to aY\mu_2 \in P$, $y = xa$, $\beta = \alpha - \mu_1 + \mu_2$ with $\mu_1 \subseteq \alpha$. 
If $G$ can be clearly identified, a relation $\Rightarrow_G$ is simply written as $\Rightarrow$. 
The reflexive and transitive closure of $\Rightarrow_G$ is denoted by $\Rightarrow_G^*$. 

The language generated by CRRG $G$ is defined by $L(G) = \{ w \in \Sigma^* \mid S \Rightarrow^*_G w \}$.
A language $L$ is a chemical reaction regular language (CRRL) if there exists a CRRG $G$ such that $L=L(G)$. 
By $\mathcal{CRRL}^{\lambda}$, we denote the class of CRRLs.

For $k \ge 0$, a CRRG $G = (U, V, \Sigma, P, S)$ is a $k$-chemical reaction regular grammar ($k$-CRRG) if the cardinality of the background set $U$ is not greater than $k$.
A language $L$ is a $k$-CRRL if there exists a $k$-CRRG $G$ such that $L=L(G)$. 
The family of $k$-CRRLs is denoted by $k$-$\mathcal{CRRL}^{\lambda}$.
From the definition, $0$-$\mathcal{CRRL}^{\lambda}$ is the same as the family of regular languages and for $k \ge 0$, it holds that $k$-$\mathcal{CRRL}^{\lambda} \subseteq$ $(k+1)$-$\mathcal{CRRL}^{\lambda}$.

\begin{prop}[Proposition 1 in \cite{okubo2022chemical}] \label{prop-bk}
For any $k \ge 1$, $B_k$ is in $k$-$\mathcal{CRRL}^{\lambda}$.
\end{prop}

\begin{figure}[tb]
    \centering
    \includegraphics[width=0.6\linewidth]{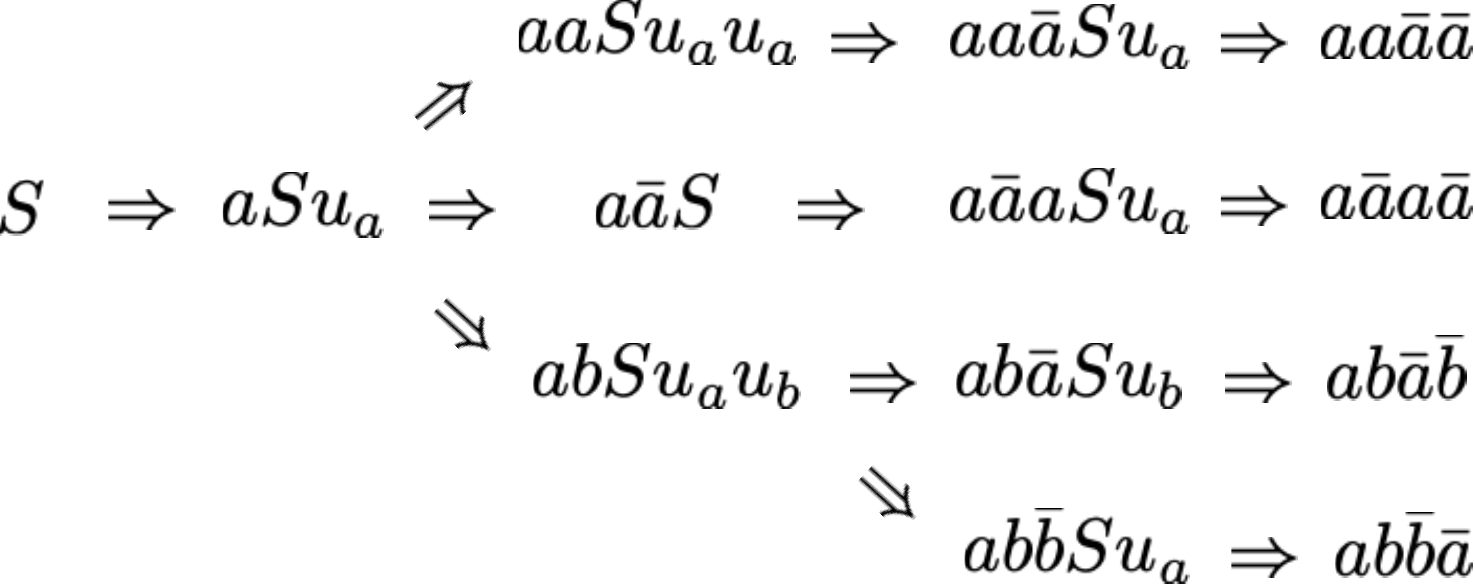}
    \caption{Successful derivations of $G$ generating strings of length four beginning with $a$. For readability, $a_1$ and $a_2$ in $\Sigma_2$ are denoted by $a$ and $b$, respectively.}
    \label{fig-bk}
\end{figure}

Let ${G}= (U, \{S\}, \Sigma_k \cup \bar{\Sigma}_k, P, S)$ be a CRRG, where $U = \{ u_{a} \mid a \in \Sigma_k \}$ and $P = \{ S \to \lambda \} \cup \{ S \to a S u_{a} \mid a \in \Sigma_k \} \cup \{ S u_{a} \to \bar{a} S \mid a \in \Sigma_k \}$. 
A derivation of $G$ starts from $S$. 
Applying a rule in $\{ S \to a S u_{a} \mid a \in \Sigma_k \}$, we obtain $S \Rightarrow a S u_{a}$.
Each occurrence of $a \in \Sigma_k$ produces one object $u_a \in U$, while a rule in $\{ S u_{a} \to \bar{a} S \mid a \in \Sigma_k \}$ outputs $\bar{a}$ and consumes $u_a$.
Thus, a right parenthesis can be generated only when the corresponding object is present.
To finish a successful derivation, all background objects must be consumed before applying $S \to \lambda$.
Figure \ref{fig-bk} illustrates successful derivations for $k=2$ generating strings of length four beginning with $a$.
Since the objects for different parentheses are consumed independently, it is easily seen that $L(G)=B_k$.

\begin{prop}[Proposition 2 in \cite{okubo2022chemical}] \label{prop-cp}
For any $k \ge 1$, $k$-$\mathcal{CRRL}^{\lambda}$ is a full semi-AFL, that is, closed under homomorphism, inverse homomorphism, intersection with regular languages, and union.
\end{prop}

\subsection{Vector addition systems with states}
For $d \ge 0$, a $d$-dimensional vector addition system with states ($d$-VASS) consists of a finite set of states $Q$ and a finite set of transitions $T \subseteq Q \times \mathbb{Z}^d \times Q$.
A configuration of a VASS is a pair $(p, \alpha) \in Q \times \mathbb{N}^d$.
A transition $t = (r, \beta, s)$ can be used in the configuration $(p, \alpha)$ if $p=r$ and $\alpha+\beta \in \mathbb{N}^d$.
Then, we obtain the next configuration $(s, \alpha+\beta)$.

The reachability problem of a VASS asks whether a VASS can transition from an initial configuration to a target configuration.

\subsection{Primitive recursive functions and time bounds}
A primitive recursive function \cite{Rogers1987} is a function obtained from the zero function, the successor function, and projection functions by finitely many applications of composition and primitive recursion. For $k \ge 1$, in the primitive recursion, $f: \mathbb{N}^{k+1} \to \mathbb{N}$ is defined from previously obtained functions $g: \mathbb{N}^k \to \mathbb{N}$, $h: \mathbb{N}^{k+2} \to \mathbb{N}$ by 
\[ f(\bm{x}, 0) = g(\bm{x}), f(\bm{x}, y+1) = h(\bm{x}, y, f(\bm{x}, y)). \]

A decision problem $A$ is decidable in primitive recursive time if there exist a deterministic Turing machine $M$ deciding $A$ and a primitive recursive function $f:\mathbb N\to\mathbb N$ such that $M$ halts within $f(|x|)$ steps on every input $x$.
Here, $|x|$ denotes the length of the input encoding.
By $\mathcal{PR}$, we denote the class of decision problems decidable in primitive recursive time.

For decision problems $A$ and $B$, a function $r$ is a primitive recursive time many-one reduction from $A$ to $B$ if it is computable in primitive recursive time and, for an input $x$, it holds that $x \in A$ if and only if $r(x) \in B$.
We write $A \le_{PR} B$ if such a reduction exists.

We use the fast-growing complexity classes $\mathbf F_m$ for $m\ge3$ and $\mathbf F_\omega$ defined in \cite{schmitz2016complexity}.
For each fixed $m\ge3$, $\mathbf F_m\subseteq\mathcal{PR}$, while $\mathcal{PR}\subsetneq\mathbf F_\omega$.
The class $\mathbf F_\omega$ is called the Ackermannian complexity class and is closed under primitive recursive time many-one reductions.
A decision problem $B$ is Ackermann-hard if $A\le_{PR}B$ for every $A\in\mathbf F_\omega$.
It is Ackermann-complete if it is Ackermann-hard and belongs to $\mathbf F_\omega$.
Since $\mathcal{PR}\subsetneq\mathbf F_\omega$, no Ackermann-hard problem belongs to $\mathcal{PR}$.

We note that finite objects, such as CRRGs, VASSes, and finite state transducers, can be represented by finite strings over a fixed finite alphabet.
In these encodings, a multiset in a CRRG is represented as a string and the integer components of vectors in a VASS are encoded using a binary representation.
For such an object $A$, we write $|A|$ for the length of its encoding.
The algorithms and time bounds for decision problems in this paper refer to these encodings.

\section{Main results} \label{sec-main}
\begin{figure}[tbp]
    \centering
    \includegraphics[width=\linewidth]{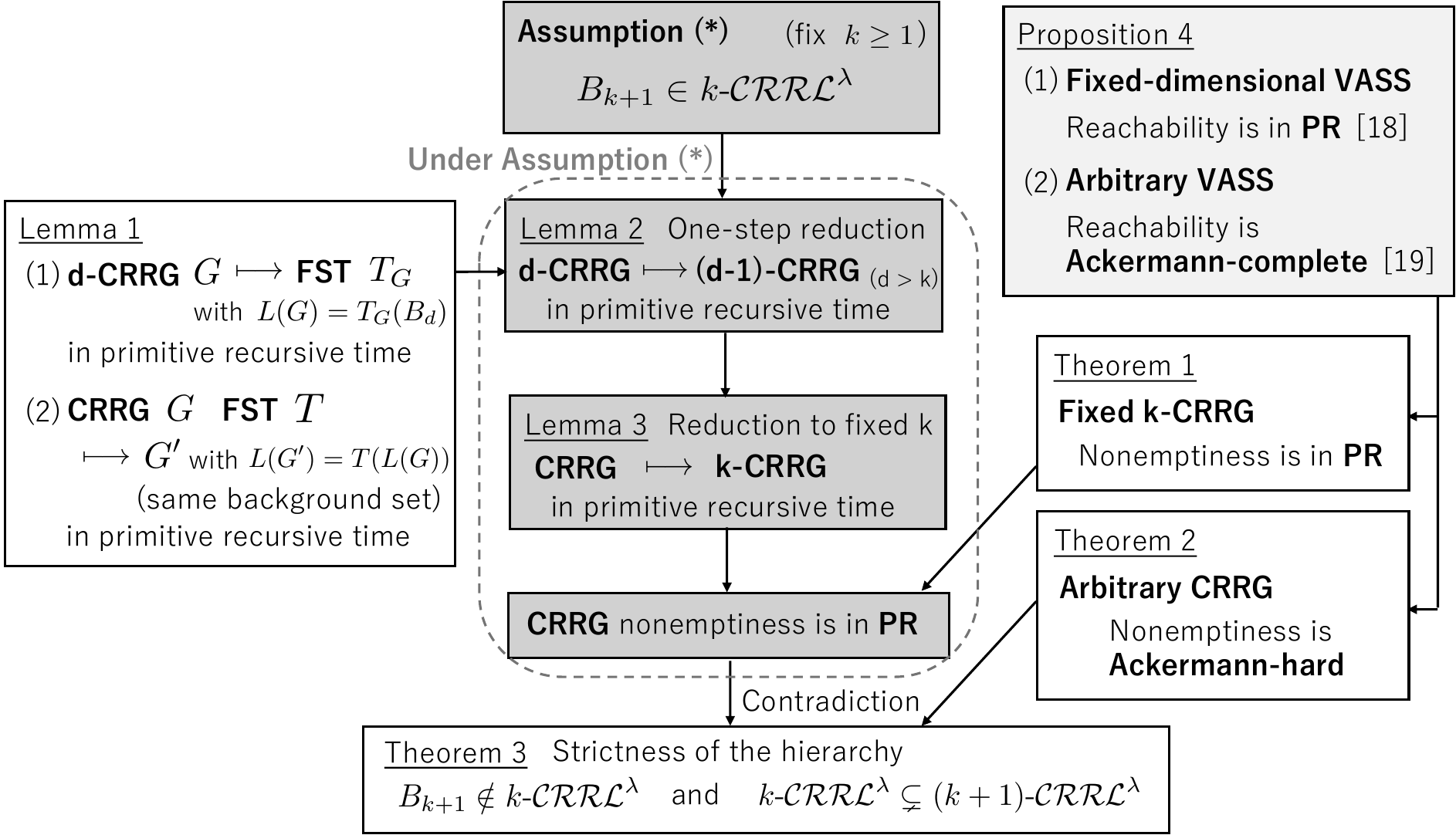}
    \caption{Outline of the proof of Theorem~\ref{thm-hierarchy}. The dashed box indicates the argument under Assumption (*). The constructions in Lemmas \ref{lem-1down} and \ref{lem-down} preserve the generated language.}
    \label{fig-proof-outline}
\end{figure}

In this section, we prove the strict hierarchy of CRRLs with respect to the background set size.
For this purpose, we give effective constructions and compare the complexity of nonemptiness with and without a fixed background set size.
Figure \ref{fig-proof-outline} gives an outline of the proof of the hierarchy theorem.

\subsection{Representation of CRRL and effective constructions}
We first recall the representation theorem for $k$-$\mathcal{CRRL}^{\lambda}$ and give effective constructions needed to reduce the background set size.

\begin{prop}[Theorem 4 in \cite{okubo2022chemical}] \label{prop_crrg-hier}
For any $k \ge 1$, $k$-$\mathcal{CRRL}^{\lambda}$ is a principal full semi-AFL.  
Specifically, a language $L$ is a $k$-$CRRL$ if and only if it holds that $L=h(g^{-1}(B_k)\cap R)$ for homomorphisms $h$, $g$, and a regular language $R$.
\end{prop}

\noindent
\textbf{Note.} In the proof for Theorem 4 in \cite{okubo2022chemical}, homomorphisms $h$, $g$, and a regular grammar $G'$ with $L(G')=R$ for simulating a CRRG $G=(U,V,\Sigma,P,S)$ are constructed as follows:
\begin{itemize}
    \item $h(r) = a$ if $r:X \mu_1 \to aY \mu_2 \in P$,
    \item $g(r) = \bar{\mu}_1 \mu_2$ if $r:X \mu_1 \to aY \mu_2 \in P$,
    \item $G' = (V, Lab(P), P', S)$, where $P' = \{ X \to rY \mid r:X \mu_1 \to aY \mu_2 \in P, a \in \Sigma \cup \{ \lambda \}, Y \in V \cup \{\lambda\},  \mu_1, \mu_2 \in U^\# \}$. Here, $Lab(P)$ means a set of labels for rewriting rules in $P$. 
\end{itemize}

\begin{lem} \label{lem-effective}
The following statements hold.
\begin{enumerate}
    \item[(1)] For a $k$-CRRG $G$, a finite state transducer $T_G$ satisfying $L(G)=T_G(B_k)$ can be constructed in primitive recursive time in $|G|$. 
    \item[(2)] For a CRRG $G$ and a finite state transducer $T$, a CRRG $G'$ satisfying $L(G')=T(L(G))$ can be constructed in primitive recursive time in $|G|+|T|$, with the same background set size as $G$. 
\end{enumerate}
\end{lem}

\begin{proof}[Proof for $(1)$]
Using $h$, $g$, and $G'$ in the proof for Theorem 4 in \cite{okubo2022chemical}, we construct a finite state transducer $T_G = (V \cup \{ q_f \},\Sigma_k \cup \bar{\Sigma}_k, \Sigma, \delta, S,\{ q_f \})$ as follows.
For each rule $X \to rY \in P'$ of $G'$, we introduce a transition $(Y, h(r)) \in \delta(X, g(r))$.
If $Y=\lambda$, the transition goes to $q_f$, that is, $(q_f, h(r)) \in \delta(X, g(r))$.
Then, it clearly holds that $L(G)=T_G(B_k)$.

By the above construction, the encoding of $T_G$ has length polynomial in $|G|$ and can be obtained in polynomial time.
Thus, $T_G$ can be constructed in primitive recursive time in $|G|$.
\end{proof}

\begin{proof}[Proof for $(2)$]
Let $G = (U,V,\Sigma,P,S)$ be a CRRG and $T = (Q,\Sigma,\Delta,\delta,q_0,F)$ be a finite state transducer, where $U$ and $\Delta$ are disjoint.
We construct a CRRG $G' = (U,V',\Delta,P',S')$ as follows:
$V' = \{ S' \} \cup \{ [X, p] \mid X \in V, p \in Q \} \cup \{ [Z, p] \mid p \in Q \}$, where $S'$ and $Z$ are the new symbols not in $V$, and
\begin{align*}
        P' = &\{ S' \to [S, q_0] \} \cup \{ [Z, f] \to \lambda \mid f \in F \} \cup P_1 \cup P_2 \cup P_3 \cup P_4 \cup P_5, 
\end{align*}
where 
\begin{itemize}
    \item $P_1 = \{ [X, p]\mu_1 \to b[Y, q]\mu_2 \mid X\mu_1 \to aY\mu_2 \in P, (q,b) \in \delta(p,a) \}$, 
    \item $P_2 = \{ [X, p]\mu_1 \to b[Z, q]\mu_2 \mid X\mu_1 \to a\mu_2 \in P, (q,b) \in \delta(p,a) \}$, 
    \item $P_3 = \{[X,p]\mu_1 \to [Y,p]\mu_2 \mid X\mu_1 \to Y\mu_2 \in P\}$, 
    \item $P_4 = \{[X,p]\mu_1 \to [Z,p]\mu_2 \mid X\mu_1 \to \mu_2 \in P\}$, 
    \item $P_5 = \{[X,p] \to b[X,q] \mid (q,b) \in \delta(p,\lambda)\}$.
\end{itemize}

The rules in $P_1$ and $P_2$ simultaneously simulate a rule of $G$ and a transition of $T$.
The rules in $P_3$ and $P_4$ simulate rules of $G$ with no output terminal symbol, without changing the state of $T$.
The rules in $P_5$ simulate transitions of $T$ which read no input symbol, without changing the nonterminal or the multiset of $G$.
The symbol $Z$ indicates that the derivation of $G$ has finished.
The nonterminal symbol $[Z, f]$ is removed only when $T$ is in the final state, and a terminal string is obtained only when the multiset is empty.
Hence, it holds that $L(G')=T(L(G))$.

From the above construction, we can see that the encoding of $G'$ has length polynomial in $|G|+|T|$ and can be obtained in polynomial time.
Thus, $G'$ can be constructed in primitive recursive time in $|G|+|T|$.
\end{proof}

\subsection{Nonemptiness problems for CRRGs}
We next consider the nonemptiness problem for CRRGs.
The following results on VASS reachability are used to compare the cases with and without a fixed background set size.

\begin{prop}[Theorem 5.4 in \cite{leroux2019reachability} and Corollary 2 in \cite{czerwinski2022reachability}] \label{prop-VASS}
\hspace{1mm}
\begin{enumerate}
    \item[(1)] For the fixed dimension $d$, the reachability problem for $d$-dimensional VASS is in $\mathbf F_{d+4}$.
    \item[(2)] The reachability problem for VASS is Ackermann-complete.
\end{enumerate}
\end{prop}

\begin{thm}[Primitive recursive decidability of nonemptiness for $k$-CRRGs] \label{thm-ne_kcrrg}
For each $k \ge 0$, the nonemptiness problem for $k$-CRRGs is decidable in primitive recursive time.
\end{thm}

\begin{proof}
If $k=0$, the result follows the polynomial-time decidability of nonemptiness for regular languages.
For $k \ge 1$, let $G = (U,V,\Sigma, P,S)$ be a $k$-CRRG with $U = \{ a_1, a_2, \cdots, a_k \}$.
For a multiset $\mu \in U^{\#}$, we set $\mathrm{vec}(\mu) = (\mu(a_1), \mu(a_2), \cdots, \mu(a_k))$.

We construct a $k$-VASS $M = (Q, T)$ as follows:
$Q = V \cup Lab(P) \cup \{ q_f \}$ and 
\begin{align*}
        T = &\{ (X, -\mathrm{vec}(\mu_1), r) \mid r: X\mu_1 \to aY\mu_2 \in P \} \\
        &\cup \{ (r, \mathrm{vec}(\mu_2), Y) \mid r: X\mu_1 \to aY\mu_2 \in P, \, Y\in V \} \\
        &\cup \{ (r, \mathrm{vec}(\mu_2), q_f) \mid r: X\mu_1 \to a\mu_2 \in P \}.
\end{align*}
Moreover, we take $(S,\mathbf 0)$ as the initial configuration and $(q_f,\mathbf 0)$ as the target configuration, where $\mathbf{0}$ represents the zero vector.

Each rule $r: X\mu_1 \to aY\mu_2$ of $G$ is simulated by two transitions $(X, -\mathrm{vec}(\mu_1), r)$  which consumes $\mu_1$ and $(r, \mathrm{vec}(\mu_2), Y)$ which produces $\mu_2$.
If $Y = \lambda$ in $r$, a transition $(r, \mathrm{vec}(\mu_2), q_f)$ is used.
The first transition can be used if and only if the current multiset contains $\mu_1$. 
If the current state is $q_f$ in the computation of $M$, there is no applicable transition.
Hence, it holds that $L(G) \ne \emptyset \iff$ $(q_f, \mathbf{0})$ is reachable from $(S, \mathbf{0})$ by $M$.

Note that in the encoding of $M$, the components of the vectors are represented in binary.
These representations can be obtained by counting the occurrences of symbols in the rules of $G$.

From the above construction, we can see that $M$ can be obtained from $G$ in polynomial time in $|G|$.
Since $k$ is fixed, Proposition \ref{prop-VASS}(1) implies that the reachability problem of $M$ is decidable in primitive recursive time.
Thus, the nonemptiness problem for $k$-CRRGs is decidable in primitive recursive time.
\end{proof}

\begin{thm}[Ackermann-hardness of nonemptiness for CRRGs] \label{thm-ne_crrg}
The nonemptiness problem for CRRGs is Ackermann-hard.
\end{thm}

\begin{proof}
Let $M=(Q, T)$ be a VASS of dimension $d$.
Note that $d$ is not bounded. 
Let $U = \{ a_1, a_2, \cdots, a_d \}$.
Consider the initial configuration $(p_0, \mathrm{vec}(\alpha))$ and the target configuration $(p_f, \mathrm{vec}(\beta))$, where $\alpha, \beta \in U^{\#}$.
For each transition $(p,\bm v,q)\in T$, we write $\bm v=(v_1,\ldots,v_d)$.

We construct a CRRG $G = (U, Q \cup \{S\}, \emptyset, P, S)$, where
\begin{alignat*}{2}
P ={}& \{S\to p_0\alpha\} \\
&\cup \{p_f\beta\to\lambda\} \\
&\cup \{p\mu_1\to q\mu_2 \mid
&& (p,\bm v,q)\in T,\,
   \mu_1(a_i)=\max\{-v_i,0\},\\
&&& \mu_2(a_i)=\max\{v_i,0\},\,
    1\le i\le d\}.
\end{alignat*}

The simulation of $M$ by $G$ is realized as follows.
First, the rule $S \to p_0 \alpha$ is applied to obtain the sentential form corresponding to the initial configuration.
Each rule of the form $p \mu_1 \to q \mu_2$ consumes the objects corresponding to the negative entries of $\bm v$ and produces those corresponding to the positive entries
of $\bm v$.
Thus, the rule can be applied if and only if the corresponding transition of $M$ can be used.
For the target configuration $(p_f, \mathrm{vec}(\beta))$, the corresponding sentential form is $p_f \beta$.
In the successful derivation, the rule $p_f \beta \to \lambda$ is applied exactly when the sentential form is $p_f \beta$. 

Hence, it holds that $L(G) \ne \emptyset \iff$ $(p_f, \mathrm{vec}(\beta))$ is reachable from $(p_0, \mathrm{vec}(\alpha))$ by $M$.

Let $N$ be the encoding length of the input instance, consisting of $M$ and the initial and target configurations.
The components of the vectors are encoded in binary, whereas each multiset in $G$ is written as a string with the required number of occurrences of each background symbol.
Since each binary-encoded number has absolute value at most exponential in $N$ and the number of components is at most polynomial in $N$,
$G$ can be constructed in time at most $2^{p(N)}$ for some polynomial $p$.
Hence, we obtain a primitive recursive time many-one reduction from the reachability problem for VASSes to the nonemptiness problem for CRRGs.
The result follows from Proposition \ref{prop-VASS}(2).
\end{proof}

\subsection{Reduction of the background set}
We now assume that $B_{k+1}$ can be generated by a $k$-CRRG for some $k\ge1$.
Under this assumption, we show how to reduce the background set size while preserving the generated language.

\begin{assum}[*] \label{assum-k}
There exists $k \ge 1$ such that $B_{k+1} \in$ $k$-$\mathcal{CRRL}^{\lambda}$.
\end{assum}

In this section, we fix $k$ which satisfies Assumption (*).

\begin{lem} \label{lem-1down}
Under Assumption (*), for a $d$-CRRG $G$ with $d > k$, a $(d-1)$-CRRG $G'$ satisfying $L(G) = L(G')$ can be constructed in primitive recursive time in $|G|$. 
\end{lem}

\begin{proof}
By Assumption (*), there exists a $k$-CRRG $H = (U, V, \Sigma_{k+1}\cup\bar{\Sigma}_{k+1}, P, S)$ with $|U|=k$ such that $L(H) = B_{k+1}$.
If $|U_G|\le d-1$, we output $G$ itself.
Otherwise, the first step of the proof is to construct a $(d-1)$-CRRG $H'$ that generates $B_d$, based on $H$.
Such a $(d-1)$-CRRG $H' = (U', V', \Sigma_{d}\cup\bar{\Sigma}_{d}, P', S)$ can be constructed as follows:
\begin{align*}
U' = &U \cup \{ u_i \mid k+2 \le i \le d \}, \\
V' = &V \cup \{ Z \}, \\
P' =  &P \cup \{ Z \to \lambda \} \cup P_1 \cup P_2 \cup P_3,
\end{align*}
where $U$ and $\{ u_i \mid k+2 \le i \le d \}$ are disjoint, and
\begin{itemize}
    \item $P_1 = \{ X \mu_1 \to a Z \mu_2 \mid X \mu_1 \to a \mu_2 \in P  \}$,
    \item $P_2 = \{ X \to a_i X u_i \mid X \in V', \, k+2 \le i \le d \}$,
    \item $P_3 = \{ X u_i \to \bar{a}_i X \mid X \in V', \, k+2 \le i \le d \}$.
\end{itemize}

To prove $L(H') \subseteq B_d$, let $w \in L(H')$ and consider a derivation $D$ of $w$ in $H'$.
Let
$h:(\Sigma_d\cup\bar{\Sigma}_d)^* \to(\Sigma_{k+1}\cup\bar{\Sigma}_{k+1})^*$, $g:(\Sigma_d\cup\bar{\Sigma}_d)^* \to \{a_i,\bar a_i\mid k+2\le i\le d\}^*$ be projections.
By omitting the applications of rules in $P_2$ and $P_3$ from $D$ and restricting the background multisets to $U$, we obtain a derivation of $h(w)$ in $H'$ using only the rules in $P\cup P_1\cup\{Z\to\lambda\}$.
These rules generate the same language as $H$.
Thus, $h(w)\in B_{k+1}$.

For each $i$ with $k+2\le i\le d$, a rule in $P_2$ produces $u_i$, and a rule in $P_3$ consumes $u_i$.
Since the number of $u_i$'s is nonnegative throughout $D$ and is zero at the end, $g(w)$ is partially balanced over the remaining pairs of parentheses $\{a_i,\bar a_i\mid k+2\le i\le d\}$.
Hence, $w \in \mathrm{shuf}(h(w),g(w))\subseteq B_d$.
Therefore, it holds that $L(H')\subseteq B_d$.

To prove $B_d \subseteq L(H')$, let $w \in B_d$.
Since $h(w)\in B_{k+1}$, there is a derivation $D$ of $h(w)$ in $H$.
By replacing the last rule of $D$ with the corresponding rule in $P_1$, we obtain a derivation $S \Rightarrow^*_{H'} h(w) Z$.

Since $g(w)$ is partially balanced over the remaining pairs of parentheses, the symbols appearing in $g(w)$ can be obtained by applying the rules in $P_2$ and $P_3$ in the correct order.
Note that $w \in \mathrm{shuf}(h(w),g(w))$.
Since the rules in $P_2$ and $P_3$ can be applied to every nonterminal and do not change the nonterminal or the multiset over $U$, we can insert these application of the rules in $P_2$ and $P_3$ into the derivation $S \Rightarrow^*_{H'} h(w) Z$ to generate $w$.
Hence, we obtain $wZ$ with an empty background multiset, and applying $Z\to\lambda$ yields $w$.
Therefore, it holds that $B_d\subseteq L(H')$.
Together with the other part, $L(H')=B_d $ holds.

From Lemma \ref{lem-effective}(1), we can construct a finite state transducer $T_G$ satisfying $L(G)=T_G(B_d)$.
Then, from Lemma \ref{lem-effective}(2), for $H'$ and $T_G$, we can also construct a CRRG $G'$ with the same background alphabet $U'$ as $H'$ such that
\[ L(G') = T_G(L(H')) = T_G(B_d) = L(G). \]
Since $|U'| = d-1$, $G'$ is a $(d-1)$-CRRG.

Next, we evaluate the time required to construct $G'$.
Let $N$ be the encoding length of $G$. 
Since $H$ is fixed and $d\le N$, we can construct $H'$ in polynomial time in $N$.
By Lemma \ref{lem-effective}(1), $T_G$ can also be constructed
in primitive recursive time in $N$.
Hence, there exists a primitive recursive function $p$ such that the total time required to construct $H'$ and $T_G$ and the sum of their encoding lengths $|H'|+|T_G|$ are bounded by $p(N)$.

From Lemma \ref{lem-effective}(2), the time required to construct $G'$ from $H'$ and $T_G$ is bounded by $q(|H'|+|T_G|)$ for some nondecreasing primitive recursive function $q$.
Thus, the total construction time is bounded by $p(N)+q(p(N))$.

Since this bound is primitive recursive in $N$, we can construct $G'$ in primitive recursive time in $N=|G|$.
\end{proof}

\begin{lem} \label{lem-down}
Under Assumption (*), for a CRRG $G$, a $k$-CRRG $G'$ satisfying $L(G) = L(G')$ can be constructed in primitive recursive time in $|G|$. 
\end{lem}

\begin{proof}
Let $N$ be the encoding length of $G$.
If the size of the background set of $G$ is at most $k$, $G' = G$ is output.
Otherwise, we apply Lemma \ref{lem-1down} to $G$ repeatedly, where $d$ equals the size of the background set of the current grammar.
Each application preserves the generated language and reduces the size of the background set, one by one, until it reaches $k$.
Since the size of the background set of $G$ is at most $N$, the number of repetitions is also at most $N$.
Hence, we obtain a $k$-CRRG $G'$ satisfying $L(G') = L(G)$.

Next, we evaluate the time required to construct $G'$.
Let $m$ be the encoding length of the current grammar.
In one round, we count the size of the background set.
If $d > k$, we apply Lemma \ref{lem-1down}.
Otherwise, we output the current grammar.

The same construction in Lemma~\ref{lem-1down} applies for every $d>k$, with $d$ determined from the current grammar.
Thus, we can take a nondecreasing primitive recursive function $p$ such that, if  the encoding length of the current grammar is $n$, both the time required for the round and the encoding length of the resulting grammar are at most $p(n)$.

We define $f$ by primitive recursion on $i$ as follows:
\[f(N,0)=N,\, \,
f(N,i+1)=f(N,i)+p(f(N,i)). \]

By induction on $i$, we show that both the time spent in the first $i$ rounds, denoted by $t_i$, and the encoding length of the grammar after those rounds, denoted by $n_i$, are at most $f(N,i)$.
For $i = 0$, we have $t_0 = 0 \le N = f(N,0)$, and $n_0 = N = f(N,0)$.
Assume that the bound $f(N,i)$ holds after $i$ rounds.
Since $p$ is nondecreasing, the following holds
\begin{itemize}
\item $t_{i+1} \le t_i+p(n_i) \le f(N,i)+p(f(N,i)) = f(N,i+1)$, 
\item $n_{i+1}\le p(n_i) \le p(f(N,i)) \le f(N,i+1)$.
\end{itemize}
Thus, the bound holds after $i+1$ rounds.

Since there are at most $N+1$ rounds, including the final round in which $G'$ is output, and $f(N,i)$ is nondecreasing in $i$, the total time is bounded by $f(N,N+1)$.
The function $f(N,N+1)$ of $N$ is primitive recursive because it is obtained by composing $f$ with the identity function $I(N)=N$ and the successor function $S(N)=N+1$ as $f(N,N+1)=f(I(N),S(N))$. 
Hence, $G'$ can be constructed in primitive recursive time in $N$.
\end{proof}

\subsection{Strictness of the hierarchy}
Combining the reduction of the background set size with the complexity results for nonemptiness, we obtain the following hierarchy theorem.

\begin{thm}[A strict hierarchy for $k$-$\mathcal{CRRL}^{\lambda}$] \label{thm-hierarchy}
For each $k \ge 1$, it holds that $B_{k+1} \notin$ $k$-$\mathcal{CRRL}^{\lambda}$.
Hence, it also holds that $k$-$\mathcal{CRRL}^{\lambda} \subsetneq$ $(k+1)$-$\mathcal{CRRL}^{\lambda}$.
\end{thm}

\begin{proof}
Assume that there exists $k\ge1$ such that $B_{k+1}\in k$-$\mathcal{CRRL}^{\lambda}$.
Let $G$ be a CRRG.
From Lemma~\ref{lem-down}, a $k$-CRRG $G'$ satisfying $L(G)=L(G')$ can be constructed in primitive recursive time in $|G|$.
Thus, nonemptiness for arbitrary CRRGs can be reduced to nonemptiness for $k$-CRRGs in primitive recursive time.
Since nonemptiness for $k$-CRRGs is decidable in primitive recursive time by Theorem~\ref{thm-ne_kcrrg}, nonemptiness for arbitrary CRRGs is also decidable in primitive recursive time.
This contradicts Theorem~\ref{thm-ne_crrg}.
Hence, $B_{k+1}$ cannot be generated by any $k$-CRRG.
\end{proof}

From Proposition \ref{prop_crrg-hier} and Theorem \ref{thm-hierarchy}, we obtain the following affirmative answer to Jantzen's conjecture.

\begin{cor}[Resolution of Jantzen's conjecture]
For each $k \ge 1$, it holds that $\widehat{\mathcal{M}}(B_k) \subsetneq \widehat{\mathcal{M}}(B_{k+1})$.
\end{cor}

\section{Consequences of the hierarchy} \label{sec-conseq}
In this section, we give consequences of the hierarchy theorem concerning fixed alphabets, non-principality, descriptional complexity, and related computing models.

\subsection{Hierarchies over a fixed alphabet}
We next consider the hierarchy over a fixed terminal alphabet.
The following corollary shows that the hierarchy remains strict if the alphabet contains at least two symbols, while every unary CRRL is regular.

\begin{cor} \label{cor-fixed-alphabet}
The following statements hold.
\begin{enumerate}
\item[(1)] For a fixed alphabet $\Sigma$ with $|\Sigma|\ge 2$ and $k\ge 1$, there exists a language $L \subseteq \Sigma^*$ such that $L \in$ $(k+1)$-$\mathcal{CRRL}^{\lambda} -$ $k$-$\mathcal{CRRL}^{\lambda}$.
\item[(2)] Every unary CRRL is regular.
\end{enumerate}
\end{cor}

\begin{proof}[Proof for (1)]
Let $h:(\Sigma_{k+1}\cup\bar{\Sigma}_{k+1})^*\to\Sigma^*$ be an injective homomorphism which maps symbols in $\Sigma_{k+1}\cup\bar{\Sigma}_{k+1}$ to distinct strings of the same length greater than $\log_2(2(k+1))$.

Let $L=h(B_{k+1})$.
Since $(k+1)$-$\mathcal{CRRL}^{\lambda}$ is closed under homomorphisms, $L$ is in $(k+1)$-$\mathcal{CRRL}^{\lambda}$.
Since $h$ is an injective homomorphism, $B_{k+1} = h^{-1}(L)$.
Hence, if $L$ is in $k$-$\mathcal{CRRL}^{\lambda}$, $B_{k+1}$ is also in $k$-$\mathcal{CRRL}^{\lambda}$ because $k$-$\mathcal{CRRL}^{\lambda}$ is closed under inverse homomorphisms. 
This contradicts Theorem \ref{thm-hierarchy}.
\end{proof}

\begin{proof}[Proof for (2)]
Every unary Petri net language of $L^{\lambda}$-type is known to be regular (\cite{hauschildt1994petri}).
Since $\mathcal{CRRL}^{\lambda}$ coincides with the family of Petri net languages of $L^{\lambda}$-type (\cite{okubo2022chemical}), the result follows.
\end{proof}

\subsection{Non-principality of CRRLs}
Although each $k$-$\mathcal{CRRL}^{\lambda}$ is a principal full semi-AFL, the hierarchy theorem shows that this is not the case for $\mathcal{CRRL}^{\lambda}$.

\begin{cor}
$\mathcal{CRRL}^{\lambda}$ is not a principal full semi-AFL.
\end{cor}

\begin{proof}
Suppose that $\mathcal{CRRL}^{\lambda}$ is the least full semi-AFL containing some language $L$.
Since $L\in\mathcal{CRRL}^{\lambda}$, there exists $k\ge 1$ such that $L$ belongs to $k$-$\mathcal{CRRL}^{\lambda}$.
Since $k$-$\mathcal{CRRL}^{\lambda}$ is a full semi-AFL containing $L$, the least full semi-AFL containing $L$ is contained in $k$-$\mathcal{CRRL}^{\lambda}$.
By Theorem \ref{thm-hierarchy}, it holds that $B_{k+1} \notin$ $k$-$\mathcal{CRRL}^{\lambda}$.
Since $B_{k+1} \in \mathcal{CRRL}^{\lambda}$, this contradicts the assumption.
\end{proof}

\subsection{Descriptional complexity of CRRLs}
We consider the minimum background set size as a measure of the descriptional complexity of CRRLs.
Using the hierarchy theorem, we show that the upper bounds on the minimum background set size under union, intersection, and shuffle are optimal.

\begin{de}
For $L \in \mathcal{CRRL}^{\lambda}$, the background set size of $L$ is defined by 
\[ \mathrm{BSize}(L) = \mathrm{min}\{ |U| \mid L=L(G), \, G = (U, V, \Sigma, P, S) \text{ is a CRRG} \ \} .\]
\end{de}

\begin{prop}
For $L_1, L_2 \in \mathcal{CRRL}^{\lambda}$, the following statements hold.
\begin{enumerate}
    \item[(1)] For $k \ge 1$, $\mathrm{BSize}(B_k) =k$,
    \item[(2)] $\mathrm{BSize}(L_1 \cup L_2) \le \mathrm{max}\{ \mathrm{BSize}(L_1), \mathrm{BSize}(L_2) \}$,
    \item[(3)] $\mathrm{BSize}(L_1 \cap L_2) \le \mathrm{BSize}(L_1) + \mathrm{BSize}(L_2)$,
    \item[(4)] $\mathrm{BSize}(\mathrm{shuf}(L_1, L_2)) \le \mathrm{BSize}(L_1) + \mathrm{BSize}(L_2)$.
\end{enumerate}
Moreover, for each of (2), (3), (4), and each $m,n \ge 1$, there exist $L_1, L_2$ with $\mathrm{BSize}(L_1) = m$ and $\mathrm{BSize}(L_2) = n$ such that equality holds.
Hence, these bounds are optimal.
\end{prop}

\begin{proof}[Proof for $(1)$]
From Proposition \ref{prop-bk} and Theorem \ref{thm-hierarchy}, it obviously holds that the minimum size of the background set for generating $B_k$ is $k$. For $k=1$, the lower bound follows because $B_1$ is not regular.
\end{proof}

\begin{proof}[Proof for $(2)$]
Let $k = \mathrm{max}\{ \mathrm{BSize}(L_1), \mathrm{BSize}(L_2) \}$.
Then, there exist $k$-CRRGs $G_1 = (U_1, V_1, \Sigma_1, P_1, S_1)$ and $G_2 = (U_2, V_2, \Sigma_2, P_2, S_2)$ such that $L(G_1) = L_1$ and $L(G_2) = L_2$.
We may assume that $V_1$ and $V_2$ are disjoint.
Using a bijection $h: U_2 \to U_1$, we can construct a $k$-CRRG $G = (U_1, V_1 \cup V_2 \cup \{ S \}, \Sigma_1 \cup \Sigma_2, P_1 \cup P'_2 \cup \{ S \to S_1, S \to S_2 \}, S)$, where $S$ is a new nonterminal symbol and $P'_2$ consists of rules obtained by applying $h$ to map the objects in $U_2$ which appear in the rules in $P_2$ to the corresponding objects in $U_1$.
Then, it holds that $L(G) = L(G_1) \cup L(G_2)$ and hence $\mathrm{BSize}(L_1 \cup L_2) \le k$.

Equality holds when $L_1=B_m$, $L_2=B_n$, since $B_m \cup B_n = B_{\mathrm{max}\{m,n\}}$.
\end{proof}

\begin{proof}[Proof for $(3)$]
For $i=1, 2$, let $G_i=(U_i,V_i,\Sigma,P_i,S_i)$ be a CRRG with $L(G_i) = L_i$ and $|U_i|=\mathrm{BSize}(L_i)$.
We may assume that $U_1$ and $U_2$ are disjoint.
We construct a CRRG $G=(U_1\cup U_2,V,\Sigma,P,S)$, where
\begin{align*}
V &= \{S\}\cup \{[X_1,X_2]\mid X_i\in V_i\cup\{\lambda\},\ i=1,2\}, \\
P &= \{S\to[S_1,S_2], \, \, [\lambda,\lambda] \to \lambda\} \cup P'_1\cup P'_2\cup P'_3,
\end{align*}
where $S$ is a new nonterminal symbol, and
\begin{itemize}
\item $P'_1 = \{ [X_1,X_2](\alpha_1+\alpha_2) \to a[Y_1,Y_2](\beta_1+\beta_2) \mid X_i\alpha_i\to aY_i\beta_i\in P_i, \, i=1,2, \, a \in \Sigma \}$,
    \item $P'_2 = \{[X_1,X_2]\alpha_1\to[Y_1,X_2]\beta_1 \mid X_1\alpha_1\to Y_1\beta_1\in P_1\}$,
    \item $P'_3 = \{[X_1,X_2]\alpha_2\to[X_1,Y_2]\beta_2 \mid X_2\alpha_2\to Y_2\beta_2\in P_2\}$.
\end{itemize}

The rules in $P'_1$ simultaneously simulate two rules in $P_1$ and $P_2$ which output the same terminal symbol.
The rules in $P'_2$ and $P'_3$ independently simulate rules in $P_1$ and $P_2$ with no output terminal symbol, respectively.
In the simulation of the derivations of $G_1$ and $G_2$ by $G$, the nonterminal symbol is removed only when both derivations have finished, and a terminal string is obtained only when both background multisets are empty.
Hence, it holds that $L(G)=L_1\cap L_2$ and $\mathrm{BSize}(L_1 \cap L_2) \le \mathrm{BSize}(L_1) + \mathrm{BSize}(L_2)$.

For equality, let $L_1$ be the set of all strings over $\Sigma_{m+n}\cup\bar{\Sigma}_{m+n}$ satisfying conditions (1) and (2) in the definition of partially balanced parentheses for each pair $(a_i,\bar a_i)$ with $1\le i\le m$.
Let $L_2$ be defined similarly for $m+1\le i\le m+n$.
Then, by the closure properties of $k$-$\mathcal{CRRL}^{\lambda}$ under homomorphisms and inverse homomorphisms, and (1) of this proposition, it holds that $\mathrm{BSize}(L_1) = m$ and $\mathrm{BSize}(L_2) = n$.
Since $L_1\cap L_2 = B_{m+n}$, equality holds.
\end{proof}

\begin{proof}[Proof for $(4)$]
For $i=1,2$, let $G_i=(U_i,V_i,\Sigma,P_i,S_i)$ be a CRRG with $L(G_i)=L_i$ and $|U_i|=\mathrm{BSize}(L_i)$, where $U_1$ and $U_2$ are disjoint.
We construct a CRRG $G=(U_1\cup U_2,V,\Sigma,P,S)$, where
\begin{align*}
V &= \{S\}\cup \{[X_1,X_2]\mid X_i\in V_i\cup\{\lambda\},\ i=1,2\},\\
P &= \{S\to[S_1,S_2], \, \, [\lambda,\lambda]\to\lambda\} \cup P'_1\cup P'_2,
\end{align*}
where $S$ is a new nonterminal symbol, and
\begin{itemize}
\item $P'_1 = \{[X_1,X_2]\alpha_1\to a[Y_1,X_2]\beta_1 \mid X_1\alpha_1\to aY_1\beta_1\in P_1\}$,
\item $P'_2 = \{[X_1,X_2]\alpha_2\to a[X_1,Y_2]\beta_2 \mid X_2\alpha_2\to aY_2\beta_2\in P_2\}$.
\end{itemize}
The rules in $P'_1$ and $P'_2$ independently simulate $G_1$ and $G_2$, preserving the order of the terminal symbols generated by each grammar.
Hence, it holds that $L(G)=\mathrm{shuf}(L_1,L_2)$ and $\mathrm{BSize}(\mathrm{shuf}(L_1, L_2)) \le \mathrm{BSize}(L_1) + \mathrm{BSize}(L_2)$.

Equality holds when $L_1=B_m$ and $L_2 = h(B_n)$, where $h(a_i)=a_{m+i}$ and $h(\bar a_i)=\bar a_{m+i}$ for $1\le i\le n$.
Indeed, $\mathrm{BSize}(L_1)=m$ and $\mathrm{BSize}(L_2)=n$ by (1), and $\mathrm{shuf}(L_1,L_2)=B_{m+n}$.
\end{proof}

\subsection{Hierarchies for the related models}
Finally, we consider the corresponding hierarchies for counter machines, labelled VASSes, and Petri nets with states.
Each counter or place is represented by one background symbol, while control states are represented by nonterminal symbols in a CRRG.
Partially blind counter machines accept by a final state with all counters zero, and labelled VASSes accept by reaching a specified target configuration, where $\lambda$-moves are allowed.

\begin{cor}
For each $k \ge 1$, the following models can accept (or generate) $B_{k}$, but cannot accept (or generate) $B_{k+1}$:
\begin{itemize}
\item partially blind one-way $k$-counter machines,
\item $k$-dimensional labelled VASSes,
\item Petri nets with states and $k$ places, generating $L^{\lambda}$-type languages.
\end{itemize}
\end{cor}

\section{Related work} \label{sec-related}
\subsection{Related models and acceptance conditions}
The language class $\mathcal{CRRL}^{\lambda}$ coincides with the classes defined by Petri nets of $L^\lambda$-type and partially blind one-way multicounter machines \cite{okubo2016computational}, \cite{okubo2022chemical}, \cite{greibach1978remarks}, \cite{jantzen1979hierarchy}.
In the setting of $\mathcal{CRRL}^{\lambda}$, rules with no terminal output are allowed, and a successful derivation requires that both the nonterminal symbol and the background multiset disappear.
For partially blind counter machines, the corresponding setting allows $\lambda$-moves and requires a final state with all counters zero.
For labelled VASSes, a word is accepted by a path between two specified configurations, where transitions labelled by $\lambda$ are allowed.
This definition of labelled VASS languages is also used in \cite{leroux2019reachability}.

For comparing resource bounds, we count background symbols, counters, or places, while keeping the finite control separate.
The numbers of control states and transitions are not bounded.
For Petri nets without control states, encoding the finite control by additional places increases the number of places.
Hence, equivalence of language classes alone does not imply equivalence with the same resource bound.

\subsection{Comparison with Dyck languages}
The representation of CRRLs by partially balanced languages can be compared with the Chomsky--Sch\"utzenberger representation theorem (\cite{berstel1979transductions}, \cite{chomsky1959algebraic}).
The family of context-free languages is the least full trio containing the Dyck language $D_2$.
For $n\ge2$, $D_n$ is context-free and $D_2=D_n\cap(\Sigma_2\cup\bar{\Sigma}_2)^*$.
Since full trios are closed under intersection with regular languages, it follows that $\widehat{\mathcal M}(D_n)=\widehat{\mathcal M}(D_2)$ for every $n\ge2$.
Thus, increasing the number of parenthesis types beyond two does not enlarge the corresponding full trio.
In contrast, our result shows that no fixed partially balanced language $B_k$ suffices to characterize all CRRLs by finite state transductions.
Moreover, $\mathcal{CRRL}^{\lambda}$ is not a principal full semi-AFL, whereas the context-free language family is the least full semi-AFL containing $D_2$.

\subsection{Known hierarchies for counter machines and Petri nets}
Greibach \cite{greibach1978remarks} showed strict hierarchies for quasirealtime partially blind counter machines and
Petri net machines.
In quasirealtime machines, the number of consecutive $\lambda$-moves is bounded by a constant, while no such restriction is imposed in this paper.

Jantzen \cite{jantzen1979hierarchy} showed that $\mathcal M(C_k)\subsetneq\mathcal M(C_{k+1})$ for every $k\ge1$ and conjectured that a similar hierarchy holds for full trios.
Since $C_k=B_k$, our main theorem proves this conjecture, where erasing homomorphisms are also allowed.

An and Thao \cite{an2005infinite} showed an infinite hierarchy of Petri net languages based on $\min\{|P|,|T|\}$, where $P$ and $T$ are the sets of places and transitions.
In their setting, each transition outputs one symbol, and strict inclusions are shown along an infinite sequence of bounds.
Our result allows rules with no terminal output and separates every pair of consecutive background set sizes.

More recently, Almagor et al. \cite{almagor2024dimension} showed a strict hierarchy for counter nets with respect to the number of counters.
Their counter nets have no $\lambda$-moves and accept by final states without any condition on the final counter values.
Our setting allows $\lambda$-moves and requires a specified final counter vector.
Thus, the two results concern different language classes.

\section{Conclusion} \label{sec-concl}
In this paper, we have investigated the hierarchy of language classes generated by CRRGs with bounded size of the background set.
We have shown that $B_{k+1}\notin k$-$\mathcal{CRRL}^{\lambda}$ for every $k\ge1$, and hence $k$-$\mathcal{CRRL}^{\lambda} \subsetneq (k+1)$-$\mathcal{CRRL}^{\lambda}$.
By the known representation theorem, this result also resolves Jantzen's conjecture affirmatively.

The proof combines effective constructions based on the representation theorem with complexity results for nonemptiness.
Under the assumption that the hierarchy collapses at some level, the background set size of any CRRG can be reduced to a fixed bound in primitive recursive time.
This contradicts the difference between primitive recursive decidability of nonemptiness for a fixed size of the background set and Ackermann-hardness of nonemptiness without such a bound.

We have also shown that the hierarchy remains strict over any fixed alphabet with at least two symbols, and that $\mathcal{CRRL}^{\lambda}$ is not a principal full semi-AFL.
Further, the minimum background set size has been considered as a measure of the descriptional complexity of CRRLs, and optimal upper bounds under union, intersection, and shuffle have been obtained.
Corresponding hierarchies have also been established for partially blind counter machines, labelled VASSes, and Petri nets with states.

There remain several issues to be investigated concerning the descriptional complexity of CRRLs.
It would be interesting to study the minimum size of the background set under other language operations, as well as its relation to the numbers of nonterminal symbols and rewriting rules.
The complexity of decision problems for CRRGs with bounded size of the background set also remains a subject for further study.

\section*{Declaration of generative AI and AI-assisted technologies in the manuscript preparation process}
During the preparation of this work the author used ChatGPT to assist with checking mathematical arguments and improve the clarity and readability of the manuscript. After using this tool/service, the author reviewed and edited the content as needed and take full responsibility for the content of the published article.







\end{document}